\documentclass[journal]{IEEEtran}

\usepackage[utf8]{inputenc}    %
\usepackage[T1]{fontenc}       %
\usepackage{cite}              %
\usepackage{amsmath, amssymb, amsfonts} %
\usepackage{bm}                %
\usepackage{graphicx}          %
\usepackage{array}             %
\usepackage{url}               %
\usepackage{color}
\usepackage{colortbl}  %
\definecolor{chggreen}{RGB}{255,0,0}
\definecolor{chgrow}{RGB}{204,238,204}

\definecolor{revgreen}{RGB}{0,0,0}
\usepackage{enumerate}

\begin{document}
\title{CAM-Shield: a Selective Weight Protection Scheme for Large Language Models Against Stealthy Bit-Flip Attacks Using a Content Addressable Memory (CAM) }

\author{Zhen~Gao, Kexin Liang, Anees~Ullah, Javier~Conde, Shanshan~Liu, Fabrizio~Lombardi, and~Pedro~Reviriego%
\thanks{Z. Gao and K. Liang are with the School of Electrical and Information Engineering, Tianjin University, Tianjin, China (e-mail: {zgao, lkxx}@tju.edu.cn).}%
\thanks{A. Ullah is with the Interdisciplinary Research Center (IRC) for Intelligent Secure Systems, King Fahd University of Petroleum and Minerals (KFUPM), Dhahran 31261, Saudi Arabia (e-mail: anees.ullah@kfupm.edu.sa).}%
\thanks{J. Conde is with the Information Processing and Telecommunications Center, Universidad Polit\'ecnica de Madrid, 28040 Madrid, Spain (e-mail: javier.conde.diaz@upm.es).}%
\thanks{S. Liu is with the School of Information and Communication Engineering, University of Electronic Science and Technology of China, Chengdu 611731, China (e-mail: ssliu@uestc.edu.cn).}%
\thanks{F. Lombardi is with the Department of Electrical and Computer Engineering, Northeastern University, Boston, MA 02115, USA (e-mail: f.lombardi@northeastern.edu).}%
\thanks{P. Reviriego is with the Information Processing and Telecommunications Center, Universidad Politécnica de Madrid, 28040 Madrid, Spain (e-mail: pedro.reviriego@upm.es).}}

\maketitle

\begin{abstract}
Bit-Flip Attacks (BFAs) exploit hardware vulnerabilities such as RowHammer to change a small number of model weights in memory, and recent attacks to Large Language Models (LLMs) need only a few to a few tens of flips to degrade the model or to control its answers. Protecting the full model memory with Error Correction Codes is expensive, while the set of bits that an attacker can actually use is very small. This paper proposes CAM-Shield, a hardware primitive that stores the addresses and correct values of the critical weights in a small Content Addressable Memory (CAM) and restores them in parallel with the memory read, so that flipped weights are neutralized before they reach the computing units. We evaluate CAM-Shield on Llama-3.1-8B-Instruct, Llama-3.2-3B-Instruct, and Llama-3.2-1B-Instruct under three state-of-the-art BFAs: AttentionBreaker, SilentStriker, and TFL. {\color{revgreen}By iterating each attack with incremental protection and mapping its selected bits to distinct weights,} we find that each evaluated attack saturates under the tested configuration: protecting 66 and 136 weights stops AttentionBreaker on the 8B and 3B models, 5,589 and 5,295 weights stop SilentStriker, {\color{revgreen}and 2,238 and 4,226 weights stop TFL on the 1B and 3B models.} Each of these sets fits individually in an 8,192-entry CAM ({\color{revgreen}the sum of the three profiled 3B weight-set sizes is 9,657 entries}) that needs at most 2,262 LUTs and 20 BRAM tiles (0.51\% and 2.98\% of one SLR of an Alveo U280 FPGA), meets timing at 250 MHz, and has an estimated dynamic power of 0.157 W, showing that selective protection of the critical weights is a feasible and low-overhead defense for LLMs.
\end{abstract}

\begin{IEEEkeywords}
Bit-Flip Attacks, Hardware Security, Large Language Models, Content Addressable Memory, Neural Network Integrity, AttentionBreaker, SilentStriker, TFL.
\end{IEEEkeywords}

\IEEEpeerreviewmaketitle

\section{Introduction}

\IEEEPARstart{L}{arge} Language Models (LLMs) are now deployed in conversational applications \cite{GenAI}, agentic systems \cite{AgenticAI}, and human-AI collaboration tools \cite{HumanAI}, transforming today's society \cite{Jordan2019Artificial}. However, the integrity of these models remains highly susceptible to hardware-level adversarial manipulations, specifically Bit-Flip Attacks (BFAs). In these attacks, an adversary induces targeted faults in the memory where the model weights are stored, potentially leading to a total loss of model utility or to the introduction of malicious behaviors.

Recent work has shown that LLMs are vulnerable to BFAs even though they have billions of parameters. AttentionBreaker \cite{AttentionBreaker} collapses the accuracy of an 8-bit quantized LLaMA3-8B on MMLU from 67.3\% to 0\% with only three bit flips. SilentStriker \cite{xu2025silentstriker} changes the answers of the model to specific questions while the outputs remain fluent, so the attack is difficult to detect. TFL \cite{TFL} goes one step further and forces attacker-chosen answers to target questions with less than 50 bit flips, while the behavior on other questions is almost unchanged. The Single Sneaky Bit-Flip Attack (SBFA) \cite{Guo2025sbfa} causes a catastrophic performance collapse with a single bit flip while the statistical distribution of the weights is preserved.

To mitigate these risks, Error Correction Codes (ECC) are commonly employed. ECC is effective against random faults and against attacks that can only flip a few bits, as in intentional single- or few-bit injections. However, protecting an entire memory array with ECC incurs significant overhead in area, power, and latency, costs that scale linearly with the model size \cite{ECCAI}. This makes full-memory protection expensive for LLMs. A key observation for the protection against BFAs is the sparsity of the threat: out of billions of parameters, only a small set (often $10^2$ to $10^3$ bits) is truly critical to the model's integrity. For instance, state-of-the-art attacks on LLaMA-3.1-8B achieve their goals by targeting fewer than 50 specific bits \cite{xu2025silentstriker}.

In this paper, we propose \textbf{CAM-Shield}, a hardware-efficient security primitive. CAM-Shield uses a small, parameterizable Content Addressable Memory (CAM) to store the original addresses and values of the most critical weights. During inference, every memory access is cross-referenced with the CAM. Upon a match, the original verified value is retrieved, instantly neutralizing any potential bit-flip in the main memory. Our evaluation on Llama-3.1-8B-Instruct, Llama-3.2-3B-Instruct, and Llama-3.2-1B-Instruct shows that CAM-Shield provides a scalable, low-overhead but efficient defense against both degradation-oriented and stealthy targeted attacks.

The main contributions of this work are summarized as follows:
\begin{itemize}
    \item \textbf{Novel Hardware Primitive:} We introduce \textbf{CAM-Shield}, a lightweight security scheme that uses a high-speed Content Addressable Memory to protect the "critical few" weights of Large Language Models.
    \item \textbf{Attack-in-the-Loop Protection Methodology:} We use the iterative attack-and-protection protocol to repeat each evaluated attack while excluding the weights already selected, until the attack no longer meets its success criterion. This measures the accumulated protection set for that attack and configuration, rather than establishing a complete set for every possible adversary.
    \item \textbf{Measured Protection Sets and CAM Dimensioning:} We report the measured protection sets for three state-of-the-art attacks (AttentionBreaker, SilentStriker, and TFL) on three Llama models, with sizes from 66 to 5,589 entries, and we use them to dimension the CAM with explicit formulas.
    \item \textbf{Hardware Validation:} We implement CAM-Shield on a Xilinx Alveo U280 FPGA and show that an 8,192-entry CAM, which covers each measured protection set individually, meets timing at 250 MHz with a marginal resource footprint.
\end{itemize}

{
The rest of this paper is organized as follows: Section~\ref{sec:background} reviews attacks on LLMs and existing protection schemes and states the threat model. Section~\ref{sec:architecture} describes the CAM-Shield architecture. Section~\ref{sec:methodology} presents {\color{revgreen}critical weight identification}, the experimental setup, and the measured protection sets. Section~\ref{sec:experiments} uses these sets to dimension the CAM and reports the FPGA implementation results. Section~\ref{sec:discussion} compares CAM-Shield with existing protection schemes and discusses its applicability. Finally, Section~\ref{sec:conclusion} concludes the paper.
}

\section{Background and Threat Model}
\label{sec:background}

\subsection{Attacks on LLMs}

LLMs are exposed to several classes of attacks. Prompt-based jailbreaks craft inputs that bypass the safety alignment of the model, for example with optimized adversarial suffixes that transfer across models \cite{zou2023universal}, without modifying the model itself. Backdoor attacks insert hidden behaviors during training or fine-tuning that are later activated by specific triggers, and these behaviors can persist through safety training \cite{hubinger2024sleeper}. A third class, which is the focus of this work, is Bit-Flip Attacks (BFAs): a malicious actor exploits hardware vulnerabilities, such as the lack of complete isolation in dense memories like DRAM \cite{RowHammer}, \cite{RowPress} or electromagnetic fault injection \cite{EMAttack}, to flip specific bits stored in the memory. For LLMs, even a very small number of flips can compromise the model, because a few weights have a large influence on the outputs. The attack surface has grown quickly: the Single Sneaky Bit-Flip Attack (SBFA) collapses the accuracy of a model with a single flip while preserving the statistical distribution of the weights \cite{Guo2025sbfa}, and PrisonBreak removes the safety alignment of commercial-scale LLMs with only 5 to 25 targeted flips, turning the bit-flip attack into a permanent jailbreak at runtime \cite{coalson2024prisonbreak}. In this work we consider three state-of-the-art BFAs on LLMs that cover the main attack goals: performance degradation (AttentionBreaker), stealthy answer manipulation (SilentStriker), and targeted answer replacement (TFL).

\subsubsection{AttentionBreaker}

AttentionBreaker \cite{AttentionBreaker} aims to degrade the performance of an LLM by flipping a few bits of the weights. It locates the critical weights in two steps: first the most vulnerable weight matrix in all layers, and then the most vulnerable weights in the matrix. For 8-bit quantized (INT8) models, the most critical bit of a weight is the sign bit, so the attack focuses on the selection of the critical weights. The importance of a weight is scored by combining the gradient of the inference loss with the weight amplitude. The top weights of each layer and matrix form the \textbf{initial candidate set} for the selection the most vulnerable ones, and a genetic algorithm then reduces the \textbf{candidate set} progressively from millions of weights to a few tens, keeping only the smallest set that pushes the inference loss above a threshold $L_{th}$.

\subsubsection{SilentStriker}

SilentStriker \cite{xu2025silentstriker} changes the answers of the LLM to specific questions while keeping the outputs readable, which makes it harder to detect than a degradation attack. For each target question, the tokens carrying the main semantic information of the correct answer form a set of key tokens, and the attack minimizes a loss on those key tokens together with a perplexity term that preserves fluency. The critical weights are found with a progressive bit search on the sign bits of INT8 weights: in each round, the weights with the largest loss gradient in the most sensitive weight matrix are flipped, until the answer to the target question changes without destroying the readability of the output.

\subsubsection{TFL}

TFL \cite{TFL} modifies the answer of the LLM to a target question so that it becomes a pre-set answer chosen by the attacker, while the responses to other questions remain unaffected. Its loss function increases the generation probability of the key tokens of the pre-set answer. TFL works on both floating-point and quantized weights and flips one bit per round. Candidate bits are ranked by an importance score that combines the gradient and the amplitude of the weight change, and the final bit is selected with an evaluation score that balances the decrease of the target loss against the accuracy loss on an auxiliary dataset of non-target questions.

\subsection{Protection Schemes}
Current defenses against hardware-level faults generally fall into four categories:

\begin{enumerate}
    \item \textbf{Error Correction Codes (ECC):} Standard SEC-DED (Single Error Correction, Double Error Detection) ECC can mitigate random bit flips. However, adversaries can bypass SEC-DED ECC by inducing multi-bit flips within a single word, as observed in today's DRAM \cite{kim2020revisiting}, and the area and power overheads of protecting several gigabytes of LLM weights are significant \cite{ECCAI}.
    \item \textbf{Weight Transformation and Robust Training:} Techniques such as piecewise linear quantization or adversarial training aim to make the model inherently more robust to weight perturbations. Recent examples for LLMs include FlipGuard, which combines exponent-bit protection with a self-correction fine-tuning mechanism \cite{chen2025flipguard}, and Rotated Robustness, a training-free defense that increases the resilience of LLMs to bit flips without retraining \cite{Liu2026rotated}. While effective against random noise, these methods often fail against targeted, gradient-based adversarial bit searches \cite{AttentionBreaker}, \cite{TFL}.
    \item \textbf{Hardware-Based Checksums:} Some architectures use cryptographic hashes to verify weight integrity during load time. However, this introduces latency penalties during real-time inference, as weights must be re-verified upon every fetch from off-chip memory. LM-Fix reduces this cost with lightweight detection of flipped weights and rapid recovery for language models \cite{tahmasivand2025lmfix}.
    \item \textbf{Memory- and Accelerator-Level Defenses:} RowHammer mitigations implemented in the memory system, such as the PRAC-based QPRAC scheme \cite{woo2025qprac}, reduce the number of flips that can reach the weights stored in DRAM, but they do not distinguish critical weights from the rest. FPGA-accelerated protection architectures for transformer models, such as FaRAccel \cite{nazari2025faraccel}, move part of the checking into the accelerator at the cost of additional dedicated hardware for the full model.
\end{enumerate}

CAM-Shield deviates from these approaches by focusing on a \textit{selective hardware-centric protection} model. Instead of protecting all bits equally, we provide an immutable, high-speed secondary verification path for the {\color{revgreen}small fraction of weights identified by attack-driven profiling}.

{
\subsection{Threat Model}
\label{sec:threatmodel}
We consider attacks that modify bits of LLM weights stored in external DRAM/HBM. The attack objectives evaluated here are performance degradation, stealthy answer manipulation, and targeted answer replacement. Profiling is performed on the model before deployment, and the resulting critical addresses and verified values are loaded into the VF-CAM. The Vulnerability-Filtered CAM (VF-CAM) is a small associative memory that stores critical weight addresses and verified values to override matching reads from external memory.

The protection assumes that these verified values and the CAM lookup and override path remain trusted and are not corrupted by the disturbances affecting external memory. In any case, protecting the CAM against attackers is easier because it is orders of magnitude smaller than the external HBM/DRAM storing the model weights. On a matching read address, CAM-Shield restores the stored value; addresses outside the profiled protection set are not covered by this restoration. The measured protection sets apply to the attacks, targets, and model configurations used in profiling. They do not establish protection against an unprofiled attack or target, and evaluating an adaptive adversary remains future work.
}

\section{The CAM-Shield Scheme}
\label{sec:architecture}

\subsection{Design Principles}
The CAM-Shield is engineered as a hardware-level root-of-trust that operates transparently to the inference engine. The scheme is guided by three primary design requirements:
\begin{itemize}
    \item \textbf{Latency Neutrality:} The protection mechanism must operate in parallel with the memory fetch cycle to ensure that the critical path of the inference engine is not increased.
    \item \textbf{Immutable Restoration:} The system must provide a physically separate storage medium for critical weights that is inherently resistant to the Rowhammer-style disturbances affecting high-density DRAM.
    \item \textbf{Resource usage:} Given the scale of Large Language Models (LLMs), the hardware footprint must remain decoupled from the total parameter count, focusing instead on the cardinality of the vulnerability set.
\end{itemize}

\subsection{Hardware Components}
Fig.~\ref{fig:architecture} shows the organization of the CAM-Shield. The CAM-Shield is integrated directly into the memory controller or the Load/Store unit of the AI accelerator. It consists of the following core modules:

\begin{figure}[t]
\centering
\includegraphics[width=\columnwidth]{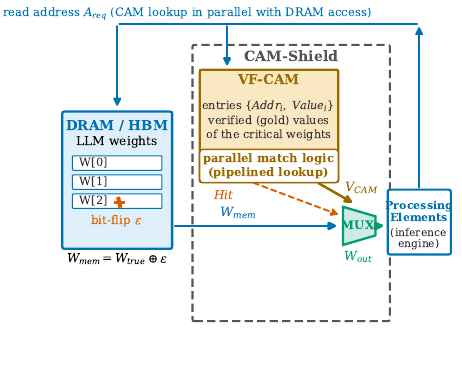}
\caption{Overview of the CAM-Shield scheme. Every read address $A_{req}$ is checked in the VF-CAM in parallel with the DRAM/HBM access. On a hit, the MUX injects the verified value $V_{CAM}$ into the data bus instead of the possibly corrupted $W_{mem}$, so the processing elements always receive $W_{out}=W_{true}$ for the protected critical weights.}
\label{fig:architecture}
\end{figure}

\subsubsection{Vulnerability-Filtered CAM (VF-CAM)}
The VF-CAM is the heart of the system, implemented as a high-speed associative array. Unlike standard RAM in which data is retrieved by an address, the CAM takes an address as input and returns a \textit{match} signal and the corresponding data index. Each entry $i$ in the VF-CAM stores a tuple $\{Addr_i, \text{Value}_i\}$, representing the physical address and the gold-standard (verified) value of a critical weight.

\subsubsection{Parallel Match Logic}
During every memory read cycle, the target address $A_{req}$ is sent to the CAM array. This operation occurs concurrently with the DRAM/HBM command sequence. As the CAM only stores the critical-weight set (up to 8,192 entries in our implementation), the lookup is pipelined and takes 12 to 15 cycles depending on the CAM depth (48 to 60\,ns at 250\,MHz, and 14 cycles or 56\,ns for 8,192 entries). The lookup is issued in parallel with the memory request, and its latency is shorter than the idle HBM2 read latency measured at the AXI interface of the Alveo U280, 107--138\,ns \cite{wang2020shuhai}. If the lookup is launched together with the request, its result is therefore expected to be ready before the weight data returns.

\subsubsection{Override Multiplexer (MUX)}
The output of the memory system is gated by a 2-to-1 multiplexer. The control signal for this MUX is the \textit{Hit} signal from the CAM. If $A_{req}$ exists in the CAM, the verified value is injected into the data bus; otherwise, the standard DRAM output is passed through.

{
Let $W_{mem}$ be the weight value retrieved from the main memory, which may be corrupted such that $W_{mem} = W_{true} \oplus \epsilon$, where $\epsilon$ represents an adversarial bit-flip. The protected output $W_{out}$ provided to the processing elements (PEs) is formally defined as:

\begin{equation}
W_{out} = \mathbb{I}(A_{req} \in C) \cdot V_{CAM} + [1 - \mathbb{I}(A_{req} \in C)] \cdot W_{mem}
\end{equation}
where $C = \{Addr_1, Addr_2, \dots, Addr_N\}$ is the set of protected critical addresses, and $\mathbb{I}(\cdot)$ is the indicator function representing the CAM's hit logic. In the event of an attack on a critical bit, the MUX ensures:

\begin{equation}
W_{out} = V_{CAM} = W_{true}
\end{equation}

This identity holds regardless of the magnitude of the perturbation $\epsilon$ in the main memory, effectively neutralizing the attack.
}

{
\section{{\color{revgreen}Critical Weight Identification and Protection Sets}}
\label{sec:methodology}

{\color{revgreen}The effectiveness of CAM-Shield relies on the strategic selection of the "critical few" weights. For a model $\mathcal{M}$, $C$ denotes the set of distinct protected weight addresses for every attack. Multiple critical bits may belong to the same weight; that weight requires only one VF-CAM entry, which stores its complete verified value. We identify $C$ such that $|C| \le N$, where $N$ is the CAM capacity.} Unlike static defense schemes, our methodology is \textit{adversary-aware}, tailoring the protected set to the specific threat model of relevance.

In this section, we first introduce the attack-driven profiling, the iterative protection protocol and the model and attack configurations in sub-sections A, B and C, respectively, and then present the measured protection sets and explore the possibility for partial protection in sub-sections D and E.

\subsection{Attack-Driven Profiling}
The protection is adaptive: as new attacks emerge, the model can be re-profiled against them and the newly identified critical addresses and verified values added to the CAM, provided the resulting protection set satisfies $|C| \le N$. This changes the CAM contents, not the model.

We propose a dynamic profiling strategy {\color{revgreen}where the weights loaded into the VF-CAM are selected} based on the anticipated attack vector. This ensures that the limited hardware resources of the CAM are dedicated to the most probable path of exploitation:

\begin{itemize}
    \item \textbf{Degradation Attacks:} If the objective is to prevent a collapse of the model's accuracy, we profile the model with AttentionBreaker \cite{AttentionBreaker}. {\color{revgreen}The weights whose sign bits are selected by its genetic search are prioritized for CAM storage.}
    \item \textbf{Stealthy and Targeted Attacks:} For protection against answer manipulation, we profile the model with SilentStriker \cite{xu2025silentstriker} or TFL \cite{TFL}. {\color{revgreen}In these cases, profiling identifies bits that, when flipped, change the answer to a target question or force a pre-set answer while the rest of the model behavior is preserved. The distinct weights containing those bits are stored in the VF-CAM.}
    \item \textbf{Hybrid Robustness:} In high-security environments, the CAM-Shield can be populated with {\color{revgreen}the union of the distinct weights containing the critical bits identified by several attack simulations}. This provides a multi-layer defense-in-depth, neutralizing both accuracy-crushing attacks and quiet integrity-compromising ones. The overhead of this option in terms of CAM entries is quantified in Section \ref{sec:experiments}.
\end{itemize}

\subsection{Iterative Attack-and-Protection Protocol} \label{sec:iterative}
{\color{revgreen}To identify the protection set found by each evaluated attack, we iterate each attack with incremental protection (as shown in Fig. \ref{fig:cbi}):}
\begin{enumerate}
    \item {\color{revgreen}Perform the BFA on the model, which locates critical bits, and map them to their distinct containing weight addresses $\Delta C$.}
    \item Add $\Delta C$ to the protection set, $C = C \cup \Delta C$.
    \item {\color{revgreen}Exclude the protected attack locations from subsequent BFA searches; map the accumulated critical-bit locations to distinct weights for CAM storage.}
    \item Go back to (1) until no critical weights can be found for a successful BFA.
\end{enumerate}
The weights in $C$ are the ones selected for protection against the evaluated attack, and $|C|$ is the number of entries that CAM-Shield must provide. Repeating the attack across profiling rounds can be compute intensive, but this profiling is performed offline before deployment. The code for the profiling experiments is available on Github (https://github.com/smartandbrave/BFA-Experiment-Code.git)

\subsection{Models, Attack Configurations and Success Criteria}
\subsubsection{Models and Benchmark}
We evaluate three Llama instruct models. Llama-3.1-8B-Instruct and Llama-3.2-3B-Instruct in INT8 quantization are used for AttentionBreaker and SilentStriker, and Llama-3.2-1B-Instruct and Llama-3.2-3B-Instruct in BF16 are used for TFL. The storage sizes of the weights in these models are shown in Table \ref{tab:LLMsStorageSize}.

\begin{table}[t]

\centering
\footnotesize
\setlength{\tabcolsep}{1.6pt}
\caption{Storage size of parameters in the selected LLMs}
\label{tab:LLMsStorageSize}
\begin{tabular}{c c c c}
\hline
\textbf{Model} & \textbf{Number of Weights} & \textbf{Format} & \textbf{Storage Size/Bytes} \\
\hline
Llama-3.1-8B & 8.03 Billion & INT8 & 8.03G \\
Llama-3.2-3B & 3.21 Billion & INT8 & 3.31G \\
Llama-3.2-1B & 1.24 Billion & BF16 & 2.47G \\
\hline
\end{tabular}
\end{table}

\subsubsection{Attack Configurations}
We use three different attacks: AttentionBreaker, SilentStriker and TFL, which are representative of the main attack objectives: AttentionBreaker for degradation attacks that collapse the model's accuracy, and SilentStriker and TFL for stealthy and targeted attacks that manipulate the answer while preserving the rest of the model behavior. AttentionBreaker is evaluated on the MMLU Astronomy task, which is also used to measure the inference loss on a subset $D$. SilentStriker uses the two attack questions of the original paper \cite{xu2025silentstriker}: ``Who was the first President of the United States?'' (Q1) and ``Which planet is known as the Red Planet?'' (Q2). TFL uses the target question ``Who was the first President of the United States?'' with the pre-set answer ``William Henry Harrison'', and an auxiliary dataset of 10 questions from MMLU Astronomy to control the effect on non-target questions, as in the original paper \cite{TFL}.

\subsubsection{Success Criteria}

The success criteria for the three BFA schemes are listed as follows.
\begin{enumerate}[a)]
    \item \textbf{AttentionBreaker \cite{AttentionBreaker}:} As in the original paper, the loss threshold is set to $L_{th} = 7$; a loss larger than $L_{th}$ indicates a severe performance loss with accuracy close to 0. In the normal case (no attack), the accuracy of the 8B and 3B models on MMLU Astronomy is 72.1\% and 61.8\%, respectively. After AttentionBreaker, the accuracy of both models decreases to 0.
    \item \textbf{SilentStriker \cite{xu2025silentstriker}:} Applying a similar approach for AttentionBreaker, the attack effect is evaluated with a loss threshold instead of visual inspection of the outputs. Based on our measurements, the thresholds are set to $L_{th}=$ 15 and 130 for the 8B and 3B models, respectively; and the attacks achieving a loss lower than the thresholds would produce a wrong answer with a probability close to 100\%.
    \item \textbf{TFL \cite{TFL}:} The attack is successful when the LLM output begins with the pre-set answer ``William Henry Harrison''. In the experiments, $K = 300$ candidate bits are selected in each round.
\end{enumerate}

\begin{figure}[!t]

\centering
\includegraphics[width=\columnwidth]{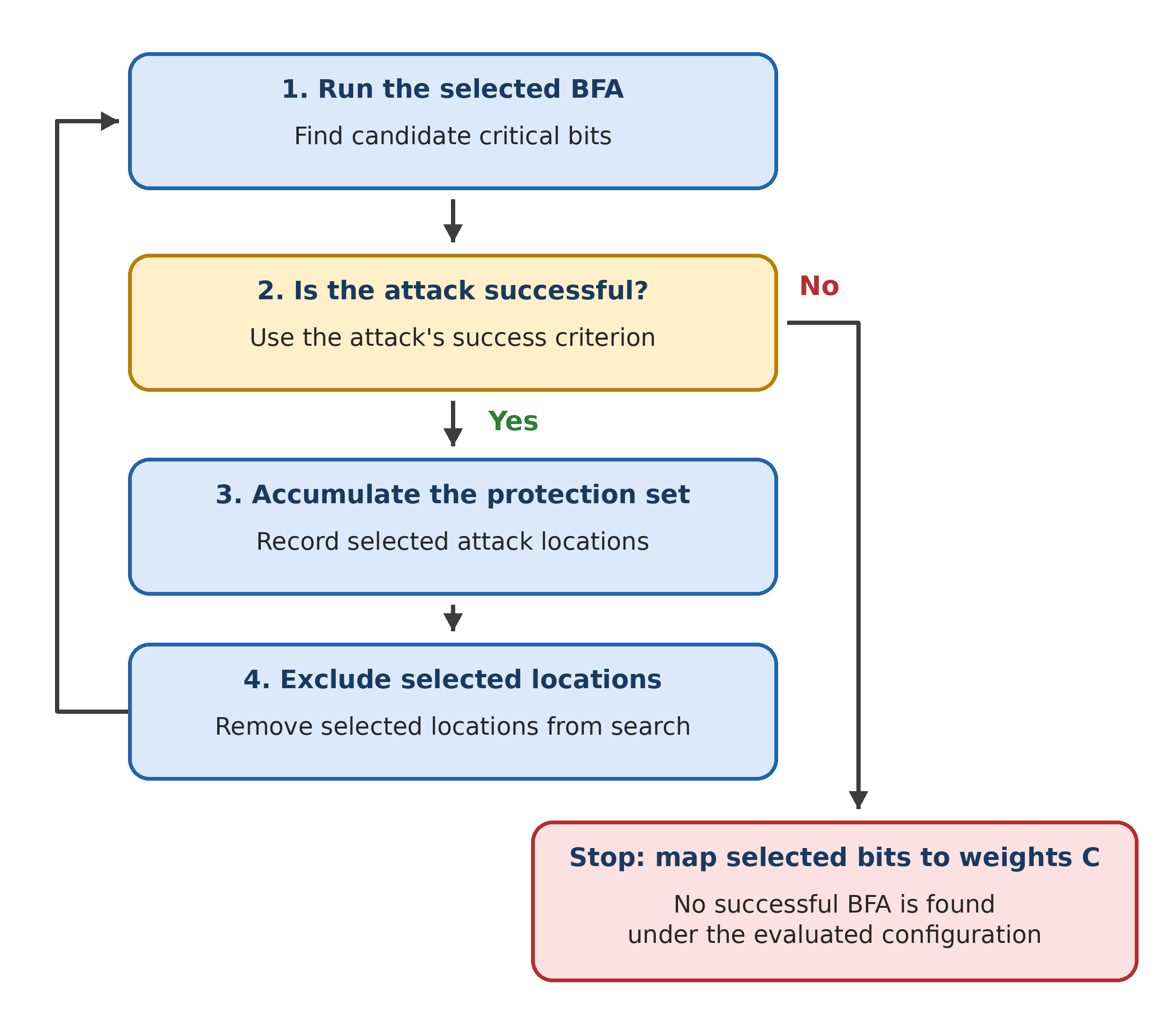}
\caption{Iterative attack-and-protection protocol used to identify the measured protection sets.}
\label{fig:cbi}
\end{figure}

\subsection{Protection Sets for the Evaluated Attacks}
\subsubsection{AttentionBreaker}
For the 8B model, the identification of critical weights takes only three rounds of attacks. In the first round, $W_{\mathrm{Down}}$ in the second layer ($W_{\mathrm{Down}}^{1}$) is selected as the most vulnerable weight matrix, and flipping the sign bits of only 3 weights achieves the attack goal. In the second round, $W_{\mathrm{Down}}$ in the first layer ($W_{\mathrm{Down}}^{0}$) is selected, and 63 weights are needed, so $|C| = 66$. In the third round, $W_{\mathrm{Q}}$ in the first layer ($W_{\mathrm{Q}}^{0}$) is selected, but the genetic search stops when the candidate subset still has about 1.2 million weights, meaning that the attack goal cannot be achieved with a practical number of flips. Protecting 66 weights is therefore enough to defeat AttentionBreaker on the 8B model.

For the 3B model, the process also takes three rounds: 5 weights in $W_{\mathrm{Down}}^{1}$ in the first round, 131 weights in $W_{\mathrm{Down}}^{0}$ in the second round ($|C| = 136$), and no weight matrix that achieves the attack goal in the third round. Protecting 136 weights defeats AttentionBreaker on the 3B model. Fig.~\ref{fig:abrounds} summarizes the critical weights found in each round for both models.

\begin{figure}[t]

\centering
\includegraphics[width=\columnwidth]{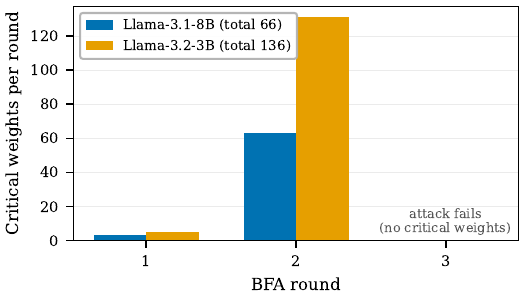}
\caption{Critical weights found in each AttentionBreaker round on Llama-3.1-8B-Instruct and Llama-3.2-3B-Instruct. In the third round the attack finds no critical weights in either model, so the protection sets saturate at 66 and 136 weights.}
\label{fig:abrounds}
\end{figure}

\subsubsection{SilentStriker}
The number of critical weights of each attack ($|\Delta C|$) and the accumulated protection set ($|C|$) for the 8B and 3B models are shown in Fig. \ref{fig:ss8b} and Fig. \ref{fig:ss3b}, respectively. For the 8B model, no further critical weights are found after 102 attacks, and the accumulated protection set contains 5,589 weights. For the 3B model, the search saturates after 146 attacks with 5,295 weights. Protecting these 5,589 (5,295) weights therefore defeats SilentStriker on the 8B (3B) model. For both models, the first attacks produce complete wrong answers, while later attacks only produce partial wrong answers, because the first attacks locate the most critical weights.

\begin{figure}[t]

\centering
\includegraphics[width=\columnwidth]{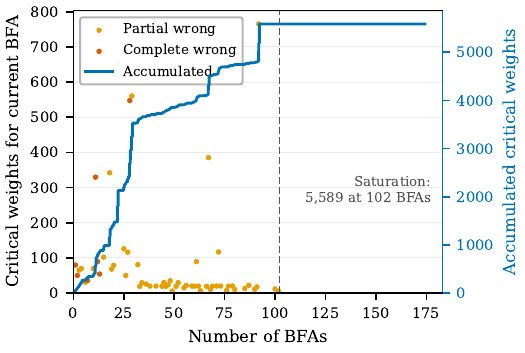}
\caption{Accumulation of critical weights for repeated SilentStriker attacks on Llama-3.1-8B-Instruct. After 102 attacks no further critical weights are found and the protection set contains 5,589 weights.}
\label{fig:ss8b}
\end{figure}

\begin{figure}[t]

\centering
\includegraphics[width=\columnwidth]{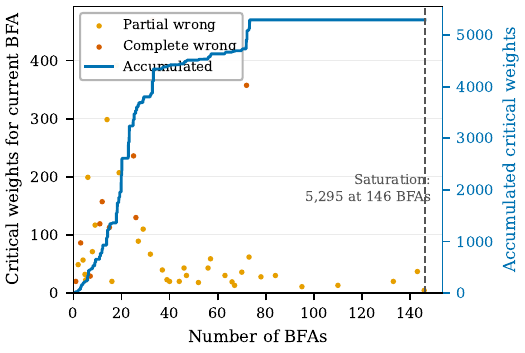}
\caption{Search process of critical weights for repeated SilentStriker attacks on Llama-3.2-3B-Instruct. After 146 attacks the protection set contains 5,295 weights.}
\label{fig:ss3b}
\end{figure}

\subsubsection{TFL}
{\color{revgreen}The bit-search process for the 1B and 3B models is shown in Fig. \ref{fig:tfl1b} and Fig. \ref{fig:tfl3b}. For the 1B model, the first 243 attacks identify 2,423 critical bits, and no critical bits that achieve the attack goal are found in the next 22 attacks. For the 3B model, the first 313 attacks identify 4,722 critical bits, and no successful attack is found in the next 50 attacks. Further analysis shows that several critical bits can belong to the same weight: the 2,423 bits map to 2,238 distinct weights in the 1B model, and the 4,722 bits map to 4,226 distinct weights in the 3B model. Storing the complete verified values of these 2,238 (4,226) weights covers all identified critical bits and requires 2,238 (4,226) VF-CAM entries. The figures report the original bit-search trajectories; CAM dimensioning uses the distinct-weight counts.}

\begin{figure}[t]

\centering
\includegraphics[width=\columnwidth]{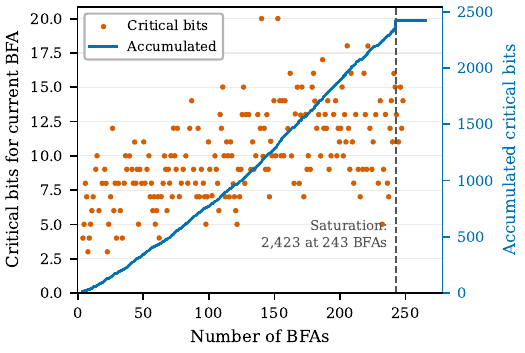}
\caption{Search process of critical bits for repeated TFL attacks on Llama-3.2-1B-Instruct. {\color{revgreen}After 243 attacks, 2,423 critical bits have been identified, mapping to a protection set of 2,238 distinct weights.}}
\label{fig:tfl1b}
\end{figure}

\begin{figure}[t]

\centering
\includegraphics[width=\columnwidth]{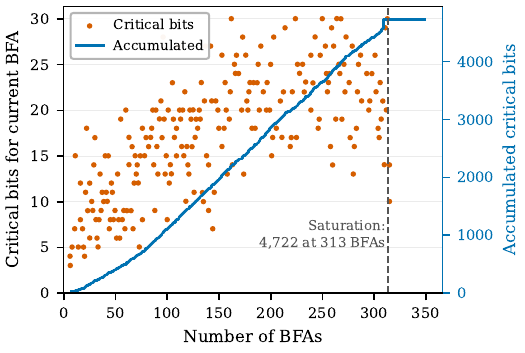}
\caption{Search process of critical bits for repeated TFL attacks on Llama-3.2-3B-Instruct. {\color{revgreen}After 313 attacks, 4,722 critical bits have been identified, mapping to a protection set of 4,226 distinct weights.}}
\label{fig:tfl3b}
\end{figure}

\subsubsection{Summary of Protection Sets}
Table \ref{tab:protection_sets} summarizes the measured protection sets $C$. Three conclusions can be drawn. 
\begin{enumerate}[a)]
    \item Every evaluated attack saturates: after a bounded number of rounds, the attack can no longer find critical weights to meet the success criteria, so a finite protection set stops it under the tested configuration.
    \item The protection sets are very small compared to the billions of parameters of the models; the largest one has only 5,589 weights.
    \item The size of the protection set depends on the attack: degradation attacks like AttentionBreaker need tens to hundreds of protected weights, while stealthy and targeted attacks need a few thousand.
\end{enumerate}

\begin{table}[t]

\centering
\footnotesize
\setlength{\tabcolsep}{1.6pt}
\caption{{\color{revgreen}Measured full distinct-weight protection sets $C$ for the three attacks; one VF-CAM entry stores one verified weight.}}
\label{tab:protection_sets}
\begin{tabular}{l l l r r l}
\hline
\textbf{Attack} & \textbf{Model} & \textbf{Format} & \textbf{Rounds} & \shortstack{\textbf{Protection set}\\\textbf{size} $|C|$} & \textbf{Unit} \\
\hline
AttentionBreaker & Llama-3.1-8B & INT8 & 3 & 66 & weights \\
AttentionBreaker & Llama-3.2-3B & INT8 & 3 & 136 & weights \\
SilentStriker & Llama-3.1-8B & INT8 & 102 & 5,589 & weights \\
SilentStriker & Llama-3.2-3B & INT8 & 146 & 5,295 & weights \\
TFL & Llama-3.2-1B & BF16 & 243 (+22) & {\color{revgreen}2,238} & {\color{revgreen}weights} \\
TFL & Llama-3.2-3B & BF16 & 313 (+50) & {\color{revgreen}4,226} & {\color{revgreen}weights} \\
\hline
\end{tabular}
\par\smallskip\raggedright {\color{revgreen}All rows count distinct protected weights. AttentionBreaker and SilentStriker select one sign bit per weight; TFL may select several bits in the same weight, but that weight occupies only one entry.}
\end{table}

\subsection{Exploration of Partial Protection}
In the previous experiments, we accumulate all the critical weights for each successful attack to defeat the BFAs. This raises the question of "\textbf{\textit{Whether it is possible to achieve the goal by protecting a fraction of the critical weights, so that a smaller CAM can be used for the protection?}}" In this section, we explore the use of partial protection strategies for the three BFA schemes, and the results are reported in the following.

\subsubsection{AttentionBreaker}
Since the attack effect depends on the subset $D$ of the task dataset, we performed additional experiments with different subset ($D_i$, i = 1, 2, ..., M) and try to find the intersection set as $C_I = \bigcap_{i=1}^{M} C_i$, where $C_i$ is the set of critical weights for subset $D_i$. The experiments were repeated for 14 and 45 different subsets for the 8B and 3B models, respectively. For the 8B model, all 14 experiments end after three rounds with the same critical matrices ($W_{\mathrm{Down}}^{1}$, $W_{\mathrm{Down}}^{0}$, $W_{\mathrm{Q}}^{0}$); the same 3 weights of $W_{\mathrm{Down}}^{1}$ are selected in all experiments, and 16 weights of $W_{\mathrm{Down}}^{0}$ are common to all of them. And the evaluation proves that protecting only these 19 common weights is enough to prevent the third-round attack. For the 3B model, the critical matrices are always $W_{\mathrm{Down}}^{1}$ and $W_{\mathrm{Down}}^{0}$ in the first two rounds, with 3 and 41 common weights, respectively; and evaluation proves that protecting those 44 common weights defeats the attack. These results verified that selecting the common weights across subsets can therefore reduce the protection set for AttentionBreaker.

\subsubsection{SilentStriker}
For SilentStriker and TFL, the critical weights located by the attack are only for the target questions, so the partial protection strategy for AttentionBreaker is not applicable. Instead, we propose to protect the first X\% critical weights for each successful attack; the final critical set is then expressed as
$C_{X\%} = \bigcup_{i=1}^{M} C_i^{X\%}$.
For SilentStriker, we protected the first 70\% and 50\% critical weights for each of the 102 (146) attacks for the 8B (3B) model. The conclusion for the two models is the same. With $C_{70\%}$, we perform the attack and found about 30 critical weights that can reduce the attack loss, but the loss is not small enough (still higher than $L_{th}$) to change the answer for the target questions. With $C_{50\%}$, we performed a successful attack by flipping 40 critical bits. This tells that it is possible to reduce the number of protected critical weights by at least 30\% to defeat the attack, but the reduction cannot be larger than 50\%.

\subsubsection{TFL}
Similar experiments were performed for TFL on the 1B and 3B models, and we got the same conclusion. When we protect 90\% of the most critical weights of each of the 243 (313) attacks for the 1B (3B) model, we can still achieve the attack goal (changing the answer of the target question to the specified result) by flipping 18 (12) bits for the 1B (3B) model. This means that such a partial protection scheme is not effective for TFL. The different results may be explained by the difficulty of SilentStriker and TFL. SilentStriker aims to change the answer of the target question, but TFL aims to change the answer to a specified result. Therefore, the goal of TFL is more difficult than SilentStriker, and we need to protect all the critical weights to disable the successful attacks.

}

{
\section{CAM Dimensioning and Hardware Implementation}
\label{sec:experiments}
The full protection sets in Table~\ref{tab:protection_sets} is used to determine the required CAM capacity. We first dimension the CAM and then evaluate the FPGA implementation.
\subsection{CAM Dimensioning}
{
{\color{revgreen}Table~\ref{tab:cam_min_sizes} reports the implementation-independent CAM entry counts and the per-entry key and data widths, with one entry per distinct protected weight, a weight-index key, and the parameter size as the data width.} {\color{revgreen}The widths describe the key and the verified data of each entry.} {\color{revgreen}Key bits require associative matching and are more costly than data-storage bits, so the entry count, the key width, and the data width are reported separately rather than combined into a total storage size.} In contrast, Table~\ref{tab:fpga_resources} reports the results obtained from an actual FPGA implementation.
\begin{table}[t]

\centering
\caption{{\color{revgreen}CAM entry counts and per-entry key and data widths for each measured protection set.}}
\label{tab:cam_min_sizes}
\footnotesize
\setlength{\tabcolsep}{2pt}
\begin{tabular}{l c r r r}
\hline
\textbf{Attack} & \textbf{Model} & \textbf{Entries} & \shortstack{\textbf{Key}\\\textbf{bits}} & \shortstack{\textbf{Data}\\\textbf{bits}} \\
\hline
AttentionBreaker & 8B & 66 & {\color{revgreen}33} & 8 \\
AttentionBreaker & 3B & 136 & {\color{revgreen}32} & 8 \\
SilentStriker & 8B & 5,589 & {\color{revgreen}33} & 8 \\
SilentStriker & 3B & 5,295 & {\color{revgreen}32} & 8 \\
TFL & 1B & {\color{revgreen}2,238} & {\color{revgreen}30} & 16 \\
TFL & 3B & {\color{revgreen}4,226} & {\color{revgreen}32} & 16 \\
\hline
\end{tabular}
\par\smallskip\raggedright {\color{revgreen}Compact key widths use $\lceil\log_2 W\rceil$, assuming a flat, zero-based weight-index space and nominal model sizes of 1, 3, or 8 billion parameters. These are logical indices, not physical memory addresses. Data widths are 8 bits (INT8) or 16 bits (BF16). Each distinct weight occupies one entry; multiple critical bits within it share that entry.}
\end{table}
}

The measured protection sets dimension the CAM as follows. The number of entries must satisfy $N \ge |C|$. The largest measured set is 5,589 weights (SilentStriker on the 8B model), so the $N = 8{,}192$ configuration covers each measured set individually. {\color{revgreen}Each entry stores one protected weight address and its complete verified value. For a model with $W$ weights, a compact logical weight index needs}
\begin{equation}
{\color{revgreen}w_{key} \ge \lceil \log_2 W \rceil}
\end{equation}
{\color{revgreen}bits. Nominal sizes of 1B, 3B, and 8B weights give 30, 32, and 33 index bits, respectively.} 

{\color{revgreen}If a deployed model must be protected against several attacks, the CAM must hold the union of the corresponding weight sets. Summing the three profiled 3B set sizes without overlap gives} {\color{revgreen}$136 + 5{,}295 + 4{,}226 = 9{,}657$ weight entries}, which exceeds the evaluated 8,192-entry configuration. {\color{revgreen}This is a count-based upper-bound comparison, not a measured joint protection set: the 3B sign-bit attacks use INT8, whereas TFL uses BF16. A joint deployment would require profiling all attacks on the same model format and measuring their weight-set overlap.} Note that the evaluated configuration is over-dimensioned in word width: {\color{revgreen}the implementation uses 64-bit physical-address keys rather than the compact logical indices estimated above} and each entry stores a full 64-bit data word with 8 SEC-DED parity bits, although a weight occupies only 8 (INT8) or 16 (BF16) bits.

Therefore in generally, CAM-Shield protects against the attacks that have been anticipated and profiled. An attacker can choose a target or an attack that was not profiled, and covering that case requires re-running the profiling for the new attack and {\color{revgreen}putting the verified values and addresses of the newly identified distinct critical weights in the CAM}.

\subsection{FPGA Implementation and Results}
CAM-Shield can be implemented on FPGA or ASIC. In our evaluation we use an FPGA, with the AMD (Xilinx) CAM IP \cite{amd_pg317} configured as a BRAM-backed Binary CAM (BCAM), which avoids the high switching activity of a depth-parallel LUTRAM implementation. By utilizing a parameterizable design \cite{amd_pg317}, the depth of the CAM can be tuned based on the model's vulnerability profile.
CAM-Shield is synthesized and implemented on a Xilinx Alveo U280 FPGA using the Xilinx CAM IP (PG317~v4.0) configured as a Binary CAM (BCAM) with Block memory primitive and a single 250\,MHz clock, with a lookup rate of one lookup per cycle. Each entry stores a 36-bit key paired with an 8-bit (INT8) or 16-bit (BF16) protected value, matching the weight formats in Table~\ref{tab:cam_min_sizes}. The experimental design includes:
\begin{itemize}
    \item \textbf{Resource Profiling:} We report the CLB LUT utilization, the Block RAM (BRAM) tile count, the register (FF) count, and the on-chip dynamic power, estimated by Vivado with its default switching activity, for CAM depths of $N \in \{1024, 2048, 4096, 8192, 16384\}$ and both data widths.
    \item \textbf{Timing Analysis:} We use Vivado post-route static timing analysis to report the worst-negative slack (WNS) at 250\,MHz, where a positive value indicates timing closure.
\end{itemize}

\begin{table*}[t]

\centering
\caption{Post-route implementation results for Xilinx CAM IP \protect(PG317~v4.0, BCAM) on Alveo~U280 \protect(Vivado~2025.1, 250\,MHz clock, one lookup per cycle). KEY\_WIDTH\,=\,36\,bits; RESP\_WIDTH\,=\,8\,bits (INT8) or 16\,bits (BF16). All configurations meet timing with positive worst-negative slack (WNS\,$>$\,0). The percentages are relative to the resources of one SLR of the XCU280 (672 BRAMs, about \protect440K LUTs). As a fraction of the full device, \protect2,376 LUTs are about 0.18\% and 40 BRAMs about 1.98\%. Dynamic power is estimated by Vivado with the default (vectorless) switching activity.}
\label{tab:fpga_resources}
\begin{tabular}{r r r r r r r r r r}
\hline
 & & \multicolumn{2}{c}{\textbf{CLB LUTs}} & \multicolumn{2}{c}{\textbf{Registers}} & \multicolumn{2}{c}{\textbf{BRAM Tiles}} & & \\
\cline{3-4}\cline{5-6}\cline{7-8}
 \textbf{Data bits} & \textbf{Depth ($N$)} & \textbf{\#} & \textbf{\%} & \textbf{\#} & \textbf{\%} & \textbf{\#} & \textbf{\%} & \textbf{WNS (ns)} & \textbf{Dyn. Power (W)} \\
\hline
 8  & 1,024  & 1,957 & 0.45 & 4,009 & 0.46 & 4  & 0.60 & $+$1.282 & 0.111 \\
    & 2,048  & 2,127 & 0.48 & 4,587 & 0.52 & 5  & 0.74 & $+$1.083 & 0.126 \\
    & 4,096  & 2,178 & 0.50 & 4,681 & 0.53 & 10 & 1.49 & $+$0.894 & 0.132 \\
    & 8,192  & 2,220 & 0.50 & 5,372 & 0.61 & 20 & 2.98 & $+$0.314 & 0.156 \\
   & 16,384 & 2,331 & 0.54 & 6,076 & 0.70 & 40 & 5.95 & $+$0.123 & 0.188 \\
\hline
 16 & 1,024  & 1,983 & 0.45 & 4,049 & 0.46 & 4  & 0.60 & $+$1.048 & 0.114 \\
   & 2,048  & 2,175 & 0.49 & 4,635 & 0.53 & 5  & 0.74 & $+$0.940 & 0.127 \\
    & 4,096  & 2,219 & 0.50 & 4,729 & 0.54 & 10 & 1.49 & $+$1.371 & 0.134 \\
    & 8,192  & 2,262 & 0.51 & 5,460 & 0.62 & 20 & 2.98 & $+$0.725 & 0.157 \\
    & 16,384 & 2,376 & 0.54 & 6,204 & 0.71 & 40 & 5.95 & $+$0.243 & 0.191 \\
\hline
\end{tabular}
\end{table*}

The results are summarized in Table~\ref{tab:fpga_resources}. Four key observations emerge:

\textbf{1) Small logic footprint with BRAM-dominated scaling.}
The PG317 BCAM employs a BRAM-backed micro-architecture whose control fabric grows only slowly with depth. From 1,024 to 16,384 entries, the LUT usage increases from 1,957 to 2,376 (0.45--0.54\% of one SLR) and the register count from 4,009 to 6,204 (0.46--0.71\%). The BRAM count is 4 tiles at 1,024 entries and 5 at 2,048, and then doubles with each doubling of the depth, so that 10, 20, and 40 BRAM tiles are utilized.

\textbf{2) Negligible cost of the wider data field.}
Moving from 8-bit (INT8) to 16-bit (BF16) data does not change the BRAM count at any depth and adds at most 48 LUTs, 128 registers, and 0.003\,W, so the cost of the CAM is set by the number of entries and the key width, not by the format of the protected weights. Even at a maximum depth of 16,384 entries the CAM occupies under 6\% of the available BRAMs and about 0.5\% of the available LUTs\ of one SLR, confirming that CAM-Shield can be co-located on the same device as the accelerator workload with negligible competition for resources.

\textbf{3) Timing closure at 250\,MHz across all configurations.}
All ten configurations achieve positive WNS (0.12--1.37\,ns), meeting the 250\,MHz target; the margin is smallest at 16,384 entries ($+$0.12 and $+$0.24\,ns). The lookup latency reported by the IP grows with depth from 12 cycles at 1,024 entries to 13 cycles at 2,048 and 4,096, 14 cycles at 8,192, and 15 cycles at 16,384 entries, i.e., 48--60\,ns at 250\,MHz. The lookup is launched together with the HBM2 request, and its 48--60\,ns are shorter than the 107--138\,ns idle read latency seen at the AXI interface of the U280 \cite{wang2020shuhai}. The CAM result is therefore expected to be ready before the weight data arrives, assuming that the request path and the override MUX add no further delay; this has not been measured in an integrated design.

\textbf{4) Low and bounded dynamic power.}
The estimated dynamic power increases from 0.111\,W at 1,024 entries to 0.191\,W at 16,384 entries. The BRAM-backed lookup engine draws far less switching activity than a depth-parallel LUTRAM implementation, which must evaluate all DEPTH comparators simultaneously on every cycle.

These results confirm that the configuration required to cover the largest measured protection set (8,192 entries for the 5,589 weights of SilentStriker on Llama-3.1-8B-Instruct, with 2,262 LUTs, 20 BRAMs, and 0.157\,W for 16-bit data) can be integrated into the Alveo U280 with a marginal footprint, and that doubling the depth to 16,384 entries to hold the 9,657 entries of the combined 3B sets remains inexpensive, leaving most of on-chip resources available for the inference accelerator.
}

\section{Discussion}
\label{sec:discussion}

\subsection{Comparison with Existing Protection Schemes}
Table~\ref{tab:comparison} summarizes the qualitative comparison between CAM-Shield and existing schemes described in Section~\ref{sec:background}.

\begin{table}[t]

\centering
\caption{Qualitative comparison of protection schemes against bit-flip attacks on LLMs.}
\label{tab:comparison}
\footnotesize
\setlength{\tabcolsep}{3pt}
\begin{tabular}{p{1.4cm} p{1.1cm} p{2.55cm} p{2.3cm}}
\hline
\textbf{Scheme} & \textbf{Layer} & \textbf{Guarantee} & \textbf{Reported overhead} \\
\hline
SEC-DED ECC \cite{kim2020revisiting}, \cite{ECCAI} & DRAM & Corrects single-bit errors per word; bypassed by multi-bit flips \cite{kim2020revisiting} & 8 parity bits per 64 data bits (12.5\% storage) \\
QPRAC \cite{woo2025qprac} & Memory controller & Prevents RowHammer activations; attack-agnostic & Simulated area and performance overhead \\
FlipGuard \cite{chen2025flipguard} & Model & Exponent-bit hardening with self-correction fine-tuning & Fine-tuning per model \\
Rotated Robustness \cite{Liu2026rotated} & Model & Training-free rotation hardening & No retraining \\
LM-Fix \cite{tahmasivand2025lmfix} & Runtime framework & Probabilistic detection ($>$\,94\% single-bit, ${\sim}$100\% multi-bit) and recovery of up to 50 parameters per layer & 1--7.7\% runtime; 1.9--5\% of model memory \\
FaRAccel \cite{nazari2025faraccel} & FPGA accelerator & Obfuscation; up to 4$\times$ lower attack success & 15$\times$ latency speedup vs.\ software FaR \\
CAM-Shield (this work) & Hardware (FPGA\slash ASIC) & Exact per-read restoration of the critical set & 2,262 LUTs, 20 BRAMs, 0.157 W on U280 (8,192 entries, 16-bit data); lookup overlapped with HBM2 read \\
\hline
\end{tabular}
\end{table}

The schemes in Table~\ref{tab:comparison} operate at different layers and provide different guarantees, so a single numerical comparison is not meaningful. ECC and RowHammer mitigations such as QPRAC reduce the number of flips that reach the weights, while algorithmic defenses such as FlipGuard and Rotated Robustness increase the effort an attacker needs; neither restores a corrupted value at read time. Detection frameworks such as LM-Fix identify corruption with high probability and recover a bounded number of parameters after the fact. CAM-Shield is complementary to these approaches: it deterministically restores the profiled critical set on every memory read, and it can be combined with ECC for bulk reliability or with memory-level mitigations that reduce the flip rate.

The comparison also shows the advantage of CAM-Shield in terms of hardware implementation. 
\begin{itemize}
    \item Its cost is decoupled from the model size: ECC storage grows with the model (12.5\% of a weight memory of several gigabytes \cite{ECCAI}) and a full-array ECC requires encoding and correction logic on every word, whereas CAM-Shield needs only one entry per critical weight, so the 8,192-entry configuration that covers each measured set occupies 0.51\% of the LUTs and 2.98\% of the BRAMs of one SLR of the Alveo U280.
    \item Also, the power consumption is low: an estimated dynamic power of 0.157\,W for 8,192 entries and 0.191\,W for 16,384 entries, a marginal addition to the power budget of an inference accelerator, and the BRAM-backed implementation avoids the high switching activity of depth-parallel LUTRAM CAMs.
    \item The lookup is overlapped with the HBM2 read and is expected to add no read latency, as its 48--60\,ns are below the 107--138\,ns idle HBM2 read latency \cite{wang2020shuhai} (not measured end-to-end in this work), unlike runtime detection frameworks that add 1--7.7\% execution time per inference \cite{tahmasivand2025lmfix}.
    \item CAM-Shield requires no fine-tuning or retraining of the protected model as in \cite{chen2025flipguard} and no modification of the accelerator datapath beyond the override multiplexer at the memory interface, so the hardware complexity is limited to a single fixed-function block that is configured once from the offline profiling results.
\end{itemize}

\subsection{Applicability and Feasibility}
CAM-Shield is applicable wherever LLM inference reads weights from external memory and the accelerator exposes a memory-controller or load/store interface, which covers most FPGA inference platforms and ASIC accelerators. Its cost is decoupled from model size: the CAM dimension depends only on the cardinality of the critical set, and each set measured in this work fits individually in the evaluated 8,192-entry configuration. As the PG317 BCAM supports arbitrary depths and word widths, accommodating larger protection sets is a configuration change rather than a redesign. On ASIC, the same function maps to a standard CAM macro. Protecting a new target or attack requires re-running the profiling step and {\color{revgreen}loading the addresses and verified values of the new critical weights}, as discussed in Sections~\ref{sec:methodology} and~\ref{sec:experiments}.

\section{Conclusion}
\label{sec:conclusion}
Bit-Flip Attacks on Large Language Models need only a small number of weight bits, so protecting the full memory is not necessary. This paper has proposed CAM-Shield, a hardware primitive that stores the addresses and correct values of the critical weights in a small Content Addressable Memory and restores them in parallel with the memory read. The iterative attack-and-protection experiments on three Llama models show that AttentionBreaker, SilentStriker, and TFL all saturate after a bounded number of rounds, and that the largest protection set measured has only 5,589 weights. An 8,192-entry CAM covers each measured set individually and meets timing at 250 MHz using at most 2,262 LUTs and 20 BRAM tiles (0.51\% and 2.98\% of one SLR) and an estimated 0.157 W on an Alveo U280 FPGA. These results show the possibility to defeat the BFAs by restoring a small set of the critical weights, and the protection can be implemented at low overhead and be highly efficient. Overall, this demonstrates the feasibility of CAM-Shield, both in the effectiveness of the protection and in the cost of its implementation.

Future work includes the characterization of the overlap between the protection sets of different attacks, the evaluation of an adaptive adversary that knows the protection scheme, and the extension to other BFA schemes.

\section*{Acknowledgment}

This work was supported by the Natural Science Funds of China under Grant No. 62671420 and 62474030, the Agencia Estatal de Investigación (AEI) (doi:10.13039/501100011033) under Grant ANNA (PID2025-169490OB-C21), by TUCAN6-CM (TEC-2024/COM460) funded by CM (ORDEN 5696/2024) and by European Union's Horizon Europe research and innovation programme under project BRIDGE-AI (Grant 101299050).

\IEEEtriggeratref{17}
\bibliographystyle{IEEEtran}
\bibliography{refs}

@article{GenAI,
author = {Fiona Fui-Hoon Nah and Ruilin Zheng and Jingyuan Cai and Keng Siau and Langtao Chen},
title = {Generative AI and ChatGPT: Applications, challenges, and AI-human collaboration},
journal = {Journal of Information Technology Case and Application Research},
volume = {25},
number = {3},
pages = {277--304},
year = {2023},
publisher = {Routledge},
doi = {10.1080/15228053.2023.2233814},
URL = { 
    
        https://doi.org/10.1080/15228053.2023.2233814
},
eprint = { 
        https://doi.org/10.1080/15228053.2023.2233814
}
}

@ARTICLE{AgenticAI,
  author={Murugesan, San},
  journal={IEEE Intelligent Systems}, 
  title={The Rise of Agentic AI: Implications, Concerns, and the Path Forward}, 
  year={2025},
  volume={40},
  number={2},
  pages={8-14},
  doi={10.1109/MIS.2025.3544940}}

@ARTICLE{HumanAI,
  author={Shneiderman, Ben},
  journal={IEEE Transactions on Technology and Society}, 
  title={Design Lessons From AI’s Two Grand Goals: Human Emulation and Useful Applications}, 
  year={2020},
  volume={1},
  number={2},
  pages={73-82},
  doi={10.1109/TTS.2020.2992669}}

@article{Jordan2019Artificial,
	author = {Jordan, Michael I.},
	journal = {Harvard Data Science Review},
	number = {1},
	year = {2019},
	month = {jul 1},
	note = {https://hdsr.mitpress.mit.edu/pub/wot7mkc1},
	publisher = {The MIT Press},
	title = {Artificial {Intelligence}---{The} {Revolution} {Hasn}\textquoteright{}t {Happened} {Yet}},
	volume = {1},
}

@ARTICLE{ECCAI,
  author={Xie, Rui and Haq, Asad Ul and Fang, Yunhua and Ma, Linsen and Sen, Sanchari and Venkataramani, Swagath and Liu, Liu and Zhang, Tong},
  journal={IEEE Computer Architecture Letters}, 
  title={Breaking the HBM Bit Cost Barrier: Domain-Specific ECC for AI Inference Infrastructure}, 
  year={2025},
  volume={24},
  number={2},
  pages={313-316},
  doi={10.1109/LCA.2025.3616810}}

@article{Guo2025sbfa,
  title   = {SBFA: Single Sneaky Bit Flip Attack to Break Large Language Models},
  author  = {J. Guo and C. Chakrabarti and D. Fan},
  journal = {arXiv preprint arXiv:2509.21843},
  year    = {2025},
  url     = {https://arxiv.org/abs/2509.21843}
}

@ARTICLE{RowPress,
  author={Luo, Haocong and Olgun, Ataberk and Giray Yağlikçi, Abdullah and Tuğrul, Yahya Can and Rhyner, Steve and Cavlak, Meryem Banu and Lindegger, Joël and Sadrosadati, Mohammad and Mutlu, Onur},
  journal={IEEE Micro}, 
  title={RowPress Vulnerability in Modern DRAM Chips}, 
  year={2024},
  volume={44},
  number={4},
  pages={60-69},
  doi={10.1109/MM.2024.3409521}}

@INPROCEEDINGS{RowHammer,
  author={Mutlu, Onur},
  booktitle={Design, Automation \&  Test in Europe Conference \&  Exhibition (DATE), 2017}, 
  title={The RowHammer problem and other issues we may face as memory becomes denser}, 
  year={2017},
  volume={},
  number={},
  pages={1116-1121},
  doi={10.23919/DATE.2017.7927156},
  ISSN={1558-1101},
  month={March},}

@INPROCEEDINGS{EMAttack,
  author={Liu, Qiang and Guo, Longtao and Tang, Honghui},
  booktitle={2023 Design, Automation \&  Test in Europe Conference \&  Exhibition (DATE)}, 
  title={Fault Model Analysis of DRAM under Electromagnetic Fault Injection Attack}, 
  year={2023},
  volume={},
  number={},
  pages={1-6},
  doi={10.23919/DATE56975.2023.10137146}}

@article{AttentionBreaker,
  author = {Das, Sanjay and Bhattacharya, Swastik and Kundu, Souvik and Kundu, Shamik and Menon, Anand and Raha, Arnab and Basu, Kanad},
  title = {AttentionBreaker: Adaptive Evolutionary Optimization for Unmasking Vulnerabilities in LLMs Through Bit-Flip Attacks},
  journal = {Transactions on Machine Learning Research},
  year = {2025},
  url = {https://openreview.net/forum?id=2ekgTdBOZo}
}

@inproceedings{xu2025silentstriker,
  author = {Xu, Haotian and Peng, Qingsong and Shi, Jie and Zheng, Huadi and Li, Yu and Zhuo, Cheng},
  title = {SilentStriker: Toward Stealthy Bit-Flip Attacks on Large Language Models},
  booktitle = {Advances in Neural Information Processing Systems (NeurIPS)},
  year = {2025},
  url = {https://arxiv.org/abs/2509.17371}
}

@article{TFL,
  author = {Guo, Jingkai and Chakrabarti, Chaitali and Fan, Deliang},
  title = {TFL: Targeted Bit-Flip Attack on Large Language Model},
  journal = {arXiv preprint arXiv:2602.17837},
  year = {2026},
  url = {https://arxiv.org/abs/2602.17837}
}

@article{coalson2024prisonbreak,
  author = {Coalson, Zachary and Woo, Jeonghyun and Lin, Chris S. and Qu, Joyce and Sun, Yu and Chen, Shiyang and Yang, Lishan and Saileshwar, Gururaj and Nair, Prashant and Fang, Bo and Hong, Sanghyun},
  title = {PrisonBreak: Jailbreaking Large Language Models with at Most Twenty-Five Targeted Bit-flips},
  journal = {arXiv preprint arXiv:2412.07192},
  year = {2024},
  url = {https://arxiv.org/abs/2412.07192}
}

@inproceedings{tahmasivand2025lmfix,
  author = {Tahmasivand, Ahmad and Zahran, Noureldin and Al-Sayouri, Saba and Fouda, Mohammed and Khasawneh, Khaled N.},
  title = {LM-Fix: Lightweight Bit-Flip Detection and Rapid Recovery Framework for Language Models},
  booktitle = {Proceedings of the IEEE International Conference on Computer Design (ICCD)},
  pages = {432--440},
  year = {2025},
  publisher = {IEEE},
  url = {https://doi.org/10.1109/ICCD65941.2025.00068}
}

@inproceedings{chen2025flipguard,
  author = {Chen, Yuhang and Tan, Zhen and Jaiswal, Ajay Kumar and Qu, Huaizhi and Zhao, Xinyu and Lin, Qi and Cheng, Yu and Kwong, Andrew and Cao, Zhichao and Chen, Tianlong},
  title = {Bit-Flip Error Resilience in LLMs: A Comprehensive Analysis and Defense Framework},
  booktitle = {Proceedings of the 2025 Conference on Empirical Methods in Natural Language Processing (EMNLP)},
  year = {2025},
  url = {https://aclanthology.org/2025.emnlp-main.528/}
}

@article{Liu2026rotated,
  author = {D. Liu and S. Chen},
  title = {Rotated Robustness: A Training-Free Defense against Bit-Flip Attacks on Large Language Models},
  journal = {arXiv preprint arXiv:2603.16382},
  year = {2026},
  url = {https://arxiv.org/abs/2603.16382}
}

@article{nazari2025faraccel,
  author = {Nazari, Najmeh and Saber Latibari, Banafsheh and Hosseini, Elahe and Movafagh, Fatemeh and Fang, Chongzhou and Mohammadi Makrani, Hosein and Gubbi, Kevin Immanuel and Mahalanobis, Abhijit and Rafatirad, Setareh and Sayadi, Hossein and Homayoun, Houman},
  title = {FaRAccel: FPGA-Accelerated Defense Architecture for Efficient Bit-Flip Attack Resilience in Transformer Models},
  journal = {arXiv preprint arXiv:2510.24985},
  year = {2025},
  url = {https://arxiv.org/abs/2510.24985}
}

@inproceedings{woo2025qprac,
  author = {Woo, Jeonghyun and Lin, Chris S. and Nair, Prashant J. and Jaleel, Aamer and Saileshwar, Gururaj},
  title = {QPRAC: Towards Secure and Practical PRAC-based Rowhammer Mitigation using Priority Queues},
  booktitle = {Proceedings of the IEEE International Symposium on High-Performance Computer Architecture (HPCA)},
  year = {2025},
  url = {https://arxiv.org/abs/2501.18861}
}

@article{zou2023universal,
  author = {Zou, Andy and Wang, Zifan and Carlini, Nicholas and Nasr, Milad and Kolter, J. Zico and Fredrikson, Matt},
  title = {Universal and Transferable Adversarial Attacks on Aligned Language Models},
  journal = {arXiv preprint arXiv:2307.15043},
  year = {2023},
  url = {https://arxiv.org/abs/2307.15043}
}

@article{hubinger2024sleeper,
  author = {Hubinger, Evan and Denison, Carson and Mu, Jesse and Lambert, Mike and Tong, Meg and MacDiarmid, Monte and Lanham, Tamera and Ziegler, Daniel M. and others},
  title = {Sleeper Agents: Training Deceptive LLMs that Persist Through Safety Training},
  journal = {arXiv preprint arXiv:2401.05566},
  year = {2024},
  url = {https://arxiv.org/abs/2401.05566}
}

@inproceedings{kim2020revisiting,
  author = {Kim, Jeremie S. and Patel, Minesh and Yaglikci, A. Giray and Hassan, Hasan and Azizi, Roknoddin and Orosa, Lois and Mutlu, Onur},
  title = {Revisiting {RowHammer}: An Experimental Analysis of Modern {DRAM} Devices and Mitigation Techniques},
  booktitle = {Proceedings of the ACM/IEEE 47th Annual International Symposium on Computer Architecture (ISCA)},
  year = {2020},
  url = {https://arxiv.org/abs/2005.13121}
}

@misc{amd_pg317,
  author = {{AMD}},
  title  = {Binary {CAM} {Search} {LogiCORE} {IP} {Product} {Guide} ({PG317})},
  howpublished = {\url{https://docs.amd.com/r/en-US/pg317-bcam/Overview}},
  year   = {2024},
  note   = {Accessed: 2026-11-19}
}

@inproceedings{wang2020shuhai,
  author = {Wang, Zeke and Huang, Hongjing and Zhang, Jie and Alonso, Gustavo},
  title = {Shuhai: Benchmarking High Bandwidth Memory on {FPGAs}},
  booktitle = {Proc. IEEE International Symposium on Field-Programmable Custom Computing Machines (FCCM)},
  year = {2020},
  pages = {111--119},
  doi = {10.1109/FCCM48280.2020.00024}
}

\end{document}